\documentclass[aps,pre,preprint,floatfix]{revtex4-2}
\usepackage{graphicx,bm,amsmath,dcolumn}
\usepackage{amssymb}
\RequirePackage{color}
\usepackage{epsfig}
\usepackage{orcidlink}
\begin{document}

\title{The subdiffusive behavior of double-strand breaks in chromatin in changing environment}

\author{Vladimir V. Papoyan \orcidlink{0000-0001-6854-4723}}
	\email{vpap@theor.jinr.ru}
	\affiliation{Bogoliubov Laboratory of Theoretical Physics, Joint Institute for Nuclear  Research, Joliot-Curie 6, 141980 Dubna, Russian Federation}
	\affiliation{Dubna State University, Universitetskaya 19, 141982 Dubna, Russian Federation}

\author{Yevgeni Sh. Mamasakhlisov  \orcidlink{0009-0008-8863-2200}}
	\email{y.mamasakhlisov@ysu.am}
	\affiliation{Institute of Physics, Yerevan State University, A. Manoogian St.1, 0025}
	\affiliation{Institute of Applied Problems of Physics Hr. Nersisyan St 25, 0014,  Yerevan, Armenia}
	
\author{Sergei Fedotov \orcidlink{0000-0003-2722-4330}}
	\email{sergei.fedotov@manchester.ac.uk}
	\affiliation{Departments of Mathematics, The University of Manchester,Oxford Road, M13 9PL Manchester,UK}

\begin{abstract}
The rotor-router walk model is applied to describe the subdiffusive behavior of chromatin.
The general mechanism of subdiffusive behavior of chromatin and specifically the double - strand breaks reparation is proposed
in terms of rotor-router walk model. The main conclusion of our work is that the ordering of the environment and mutual adaptation of
chromatin and nuclear structures causes the subdiffusive behavior of the chromatin and double-strand breaks.

\end{abstract}

\maketitle

\section{Introduction: The Dynamic Genome in a Responsive Medium}

The eukaryotic nucleus represents a physical system of staggering complexity, characterized by a duality that has long perplexed biophysicists: the genome must maintain a high degree of structural organization to preserve genetic integrity, yet it must simultaneously exhibit dynamic fluidity to facilitate essential processes such as transcription, replication, and DNA repair. This report addresses the fundamental physical mechanisms governing chromatin dynamics, specifically focusing on the motion of Double-Strand Breaks (DSBs). While the static architecture of the genome—from nucleosome wrapping to Topologically Associating Domains (TADs)—has been mapped with increasing precision, the time-dependent behavior of chromatin \textit{in vivo} remains a frontier of theoretical biology.

Current paradigms often model chromatin as a polymer moving through a viscoelastic medium, applying frameworks like the Rouse model or Fractional Brownian Motion (fBM) \cite{oliveira_2021}. These models typically treat the nuclear environment as a passive "bath"—a background field of thermal noise and obstacles that impedes motion but remains fundamentally unchanged by the passage of the polymer. However, experimental evidence increasingly suggests that the nuclear environment is far from passive. It is an "active environment", continuously remodeled by ATP-dependent molecular machines, phase separation events, and epigenetic modifications triggered by the genome itself \cite{ghosh_2025,eshghi_2023}. This "active environment" is responsible for many cell processes, including reparation of Double-Strand Breaks (DSB) caused by various factors, such as chemical modification, electro-magnetic irradiation, etc. The DSB reparation is a high-stakes biological operation where the physics of motion dictates survival. DSBs are lethal lesions; failure to repair them leads to apoptosis, while incorrect repair leads to chromosomal translocations and cancer \cite{krawczyk_2012}. The repair process, particularly the Non-Homologous End Joining (NHEJ) and Homologous Recombination (HR) pathways, requires the physical translocation of DNA ends to find a ligation partner or a homologous template.

A central paradox in DSB repair is the balance between mobility and fidelity. High mobility would theoretically minimize the search time for a repair partner, allowing the broken ends to explore the nuclear volume rapidly. However, unrestricted motion increases the probability of encountering "illegitimate" partners—other broken ends on different chromosomes—leading to translocations \cite{krawczyk_2012}. Conversely, if chromatin were rigid and immobile, broken ends might never meet, leading to persistent damage.

Experimental tracking of DSBs reveals such a specific type of motion as subdiffusion that resolves this paradox. Unlike simple diffusion (Brownian motion), where the Mean Square Displacement (MSD) scales linearly with time $MSD\propto t$, chromatin loci exhibit anomalous diffusion where $MSD\propto t^{\alpha}$  with $\alpha < 1$ \cite{shukron_2019_cell}. The exponent $\alpha$ varies significantly depending on the organism and the genomic context, ranging from $\alpha\approx 0.3$ in yeast to $\alpha\approx 0.7$ \cite{shukron_2019_cell}. This subdiffusive regime implies that while chromatin is mobile locally, its global exploration is severely constrained. This "caged" motion supports positional stability, ensuring that broken ends essentially remain in the vicinity of their break point, maximizing the chance of correct re-ligation while minimizing dangerous long-range interactions \cite{shukron_2019_cell}. The supposed mechanism of so specific type of dynamics is the environmental remodeling triggered by DSB. The earliest marker, the phosphorylation of histone $\gamma H2AX$, spreads over megabases of DNA, creating a modified chromatin domain \cite{shukron_2019_cell}. This is followed by the recruitment of mediator proteins like MDC1, and ubiquitin ligases RNF8 and RNF168, which alter the ubiquitylation state of the local chromatin.

Crucially, these biochemical events lead to the accumulation of 53BP1, a key repair factor that has been shown to undergo Liquid-Liquid Phase Separation (LLPS) \cite{banani_2017,kilic2019}. 53BP1 forms localized condensates—liquid droplets—that compartmentalize the damage site. These droplets exclude certain macromolecules while concentrating others (like p53), effectively creating a distinct "micro-reactor" within the nucleoplasm \cite{huang_2025}. From a physical perspective, this implies that the "medium" through which the DSB moves is being actively constructed by the presence of the DSB itself. The local viscosity, mesh size, and cross-linking density are evolving in real-time. A model that assumes a static viscoelastic bath cannot capture this dynamic. The Rotor-Router Walk (RRW) model, which we detail in
Section III was specifically designed to describe the process of walking depending on the
medium that is rewritten by the walker. This model does not consider the specific biochem-
ical reactions behind the repair of double-strand breaks (DSBs), but rather focuses on the
general mechanisms of the walk and the environment reconstruction.

\section{Limitations of State-of-the-Art Stochastic Models}

The existing models fits excellently to MSD curves, but they often lack mechanistic explanatory power regarding the active nature of the nucleus.

\subsection{The Rouse-Like Polymer Models}
The Rouse-like models treat chromatin as a linear polymer of $N$ beads connected by harmonic springs, immersed in a viscous solvent. The microstate of the system is described by positions of the beads $\mathbf{R}=(\mathbf{r}_1, ..., \mathbf{r}_N)^T$. The beads can be connected in a linear chain \cite{doi_1986} or additionally connected by random cross-links to mimic long-range interactions \cite{amitai_2013,shukron_2017_PRE}.
\begin{equation}
	\partial_t\mathbf{R}=\hat{M}\mathbf{R}+\sqrt{2D}\partial_t\mathbf{\omega},
\end{equation}
where $\hat{M}$ is the matrix, describing beads connectivity, $D$ is the diffusion coefficient, and $\mathbf{\omega}$ components are independent white noise with mean $0$ and variance $1$.

They predict a subdiffusive exponent of $\alpha=0.5$ at intermediate timescales, arising from the connectivity of the chain. They elegantly explain the baseline subdiffusion due to polymer connectivity, assuming a passive, homogeneous solvent (the "heat bath"). It cannot explain exponents significantly different from 0.5 without ad-hoc modifications. It does not account for the heterogeneous, crowded nature of the nucleoplasm or the specific biological constraints of loops and territories. Most importantly, these models cannot capture the non-linear feedback of environmental remodeling.

\subsection{Fractional Brownian Motion (fBM)}
Distinguishing between normal and anomalous diffusion usually relies on analyzing the mean-squared displacement (MSD). 
Two distinct stochastic processes have been proposed to account for subdiffusion. One of them is fractional Brownian motion (fBM), a generalization of classical Brownian motion, with MSD satisfying $\langle x(t) ^2\rangle\propto t^{2H}$, where $0 < H < 1$ is the Hurst exponent \cite{mandelbrot}. In fact, fBM is a generalization of Brownian motion that introduces long-range temporal correlations (memory) into the noise term. 
fBM of index $H$ is the mean-zero Gaussian process $B_H(t)$ whose covariance function is given
$\mathbb{E}[B_H(s),B_H(t)]=\frac{\sigma^2}{2}(s^{2H}+t^{2H}-|t-s|^{2H})$ with $t,s > 0$ and $\sigma^2=\mathbb{E}(B_H(1)^2)$.

For chromatin, $H<0.5$, indicating anti-correlated motion (a step forward is likely followed by a step backward)\cite{magdziarz_2009}. fBM is currently the standard for fitting single-particle tracking (SPT) data because it captures the viscoelastic nature of the crowded nucleus. It models the "caging" effect well. At the same time, fBM is a phenomenological description of noise, not a mechanistic model \cite{weber_2010,metzler_2004,polovnikov_2019}. It parameterizes the environment's resistance but does not explain why the environment acts that way. It assumes the viscoelastic properties are intrinsic and stationary, whereas in DNA repair, the environment is dynamic and evolving. It treats the "memory" as a mathematical kernel rather than a physical structural state \cite{magdziarz_2009}.

\subsection{Continuous Time Random Walk (CTRW)}
Another one, CTRW generates subdiffusion by introducing random waiting times between jumps, drawn from a heavy-tailed (power law) distribution. This corresponds to a particle getting trapped in deep energy wells \cite{hou_2018,bronstein,he_2008,lubelski_2008}.
The CTRW is equivalently described by the fractional Fokker-Planck equation (FFPE)
\begin{equation}
	\partial_t P(x,t)={}_{0}\mathcal{D}_{t}^{1-\alpha}\bigg[-\partial_x F(x) + \frac{Q}{2}\partial_x^2\bigg]P(x,t), 
\end{equation}
where $F(x)$ is the external force and the operator ${}_{0}\mathcal{D}_{t}^{1-\alpha}$, is the fractional derivative of the Riemann-Liouville type.

It intuitively models binding events (e.g., a locus binding to the nuclear matrix).
CTRW is a non-stationary process that exhibits "aging" (the diffusion coefficient effectively decreases over time) and weak ergodicity breaking. While some aging is observed in biological systems, rigorous statistical tests often reject CTRW in favor of fBM for chromatin loci \cite{magdziarz_2009}. Furthermore, the "traps" in CTRW are static; in the nucleus, the "traps" (binding sites) are dynamic and regulated.

\subsection{Active Matter Models}
Recent "active polymer" models incorporate non-equilibrium forces (dipoles) to represent molecular motors \cite{eshghi_2023} that is 
acknowledge the ATP-dependent nature of the nucleus. Adding random active noise typically leads to superdiffusion $\alpha > 1$ or enhanced diffusion, not the robust subdiffusion observed for constrained chromatin. These models often struggle to reconcile the high energy input with the confined motion, unless "active noise" is artificially tuned to be highly correlated \cite{brahmachari_2024}, where chromosomes were studied as a coarse-grained polymer model where microscopic motor activity is captured via an additive temporally persistent noise in the overdamped equation of motion of the $n$th active
monomer in a thermal bath at temperature $T$ as
\begin{equation}
\gamma\partial_t\mathbf{r}_n = -\nabla_n{U} + \xi_n(t) + f_n(t),
\end{equation}
where $\gamma$ is the drag coefficient and $-\nabla_n{U}$ is passive forces derived from the polymer potential, like the
Thermal fluctuations, represented by $\xi_n(r)$, are uncorrelated, while the active noise $f_n(t)$ is correlated
$\langle f_n(t)f_m(t')\rangle=F^2\exp(-\frac{|t-t'|}{\tau})\delta_{nm}$. The amplitude of active noise $F$ is responsible for the number 
of motors within the monomer.

It was shown, in particular, that activity drives correlated motion over long distances and a regime of dynamic compaction into a globally collapsed, entangled globules.

We propose a novel theoretical framework based on the Rotor-Router Walk (RRW) model \cite{Pr,PrDh,SOC,Dh,our16,our15,CoSp,Propp,FlLePe}. Unlike stochastic models that rely on random forces, the RRW describes a derandomized walk on a graph in which the moving particle (the chromatin locus) systematically alters the local topology of the environment (the "rotors") along its trajectory, and this altered environment determines the next step of the walk. We posit that the subdiffusive behavior observed in chromatin is not merely a consequence of passive crowding but is an emergent property of mutual adaptation—a feedback loop where chromatin shapes its environment, and the organized environment subsequently steers chromatin motion. This "self-directing" mechanism provides a robust physical explanation for the positional stability of DSBs, the formation of repair foci, and the maintenance of chromosome territories \cite{meaburn2007}.

\section{The Rotor-Router Walk model}\label{RRW}

\begin{figure}[htbp]
\centerline{\includegraphics[height=130pt]{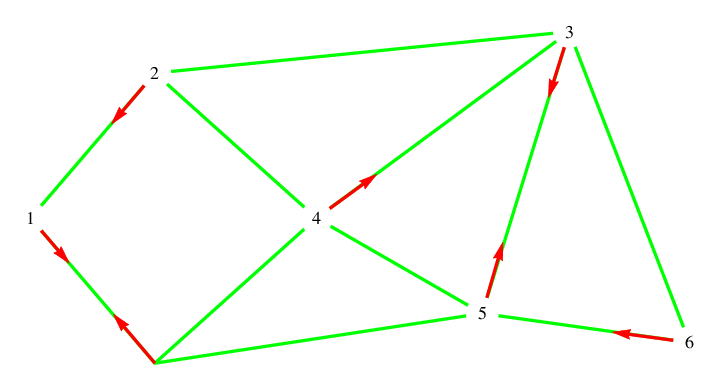}}
	\caption{The rotor-router on directed graph. The configuration of arrows is initial one. The sequence of the visited sites is numbered after 6 steps of walk.}
\label{fig_1}
\end{figure}

The model of the RRW can be defined as follows. Consider a directed graph with
arrows attached to vertices. The arrow in every vertex is directed to one of its neighbors
on the graph. A particle called usually walker performs a walk jumping from a vertex to a
neighboring vertex. Arriving to a given vertex, the walker changes direction of the arrow in this
site in a prescribed order and moves to the neighbor pointed by new position of the arrow Fig.\ \ref{fig_1}. The order of the arrow's direction change can be arbitrary but should be the same for any vertex of the graph during the whole time of motion of walker. Thus, given an initial orientation of arrows on the whole graph, the RRW is quite deterministic.

The rotor-router walk is the latter and most frequently used name of the model introduced independently by researchers in different communities during the last two decades. The previous names Self-directing walk first introduced by V.B. Priezzhev (1996) \cite{Pr} and  Eulerian walkers by \cite{PrDh}
reflected its connection with the theory of self-organized criticality \cite{SOC} and the Abelian sandpile model \cite{Dh}. Cooper and Spencer (2006) \cite{CoSp} called the model P-machine after Propp (2001) \cite{Propp} who proposed the rotor mechanism as the way to derandomize models of random walks such as the internal diffusion-limited aggregation.

The rotor-router walk on a graph is a discrete-time walk according to the subdiffusion law:
\begin{equation}
\langle r^2\rangle\sim t^{\frac{d}{d+1}},
\label{sub}
\end{equation}
where $r$ is the walker displacement, $t$ is the number of steps, and $d$ is the system dimensionality \cite{FlLePe}.
The motion of the walker is accompanied by a deterministic evolution of arrow configurations randomly placed on the vertices of the graph. The deterministic change of the graph properties describes the environment evolution.

To shed light onto the connection between the environment reorganization and subdiffusion law we need to give some definitions and properties of RRW following the authors of \cite{our15} and \cite{our16}.

\subsection{The dynamics of RRW}\label{dynamics}

\begin{figure}[htbp]
\centerline{\includegraphics[height=80pt]{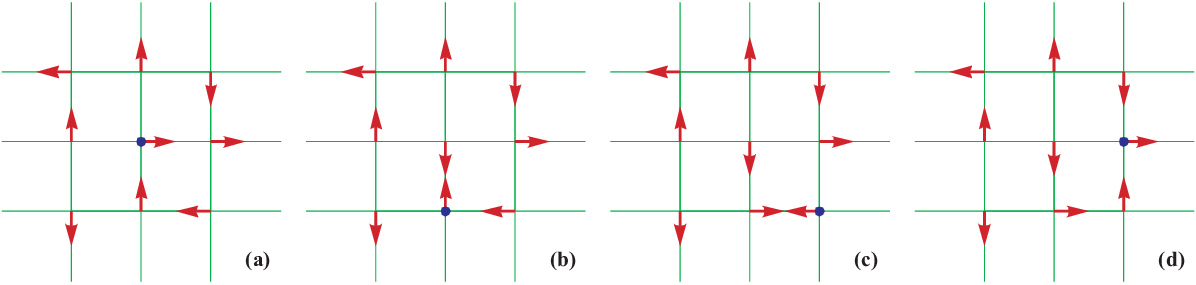}}
\caption{The rotor-router walk on the square lattice. (a) The walker (filled circle) is initially in the center of lattice,
where the arrow points "right". (b) The walker turns the arrow clockwise and moves downward.
(c) The next clockwise turn sends the walker to the right.
(d) The final position of the walker is in the middle of the right side.}
\label{fig_2}
\end{figure}

For simplicity we will restrict ourselves by consideration of the RRW on the infinite square lattice with clockwise rotor mechanism at each site. In the initial rotor state, the arrows at each lattice site are directed randomly in one of four directions with equal probabilities, and the walker is at the origin. At each step of discrete time, the walker arriving at a site rotates the arrow at that site 90 degrees clockwise, and moves to the neighboring site pointed out by the new position of the arrows.
 Three steps of the RRW on the square lattice are shown in Fig.\ \ref{fig_2}.

\subsection{The loop weak reversibility}\label{reversibility}

\begin{figure}[htbp]
\centerline{\includegraphics[height=140pt]{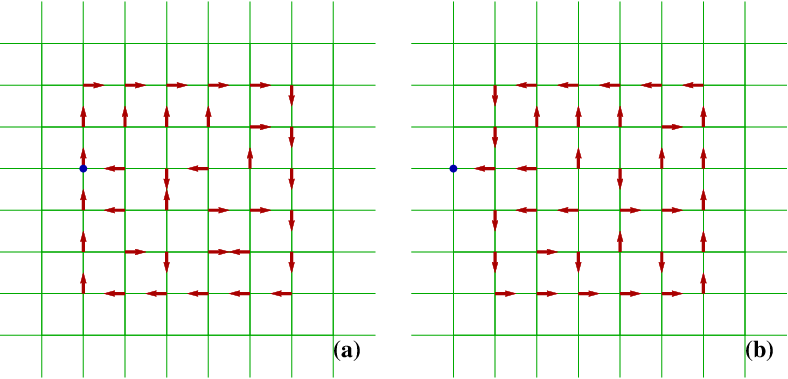}}
\caption{The walker entered into a clockwise cycle at a specific site (label) indicated by red circle on the pane (a). On the pane (b) the former clockwise cycle is presented, where arrows are already rotated anti-clockwise, while the walker is already leaved the cycle. Almost all the inner sites in the loop have been visited, with either a full or partial rotation of the arrows.}
\label{fig_terra}
\end{figure}

In \cite{our15} the motion of a RRW walker within closed clockwise contours formed by arrows that emerged in random rotor configurations on an infinite square lattice  has been considered. And the property of weak reversibility has been proved: even though the configuration of rotors inside the contour is random, the RRW inside the contour demonstrates some regularity. Namely, the walker entering the clockwise contour $\mathcal{C}$ in a vertex $v \in \mathcal{C}$ only leaves the contour at the same vertex $v$. These vertices $v$ are called labels. Then the clock-wise orientation of rotors on $\mathcal{C}$ becomes anti-clockwise as it is shown in in Fig.\ \ref{fig_terra}.

This necessitates the walker remaining within the loop for a significant period, allowing for full or partial rotation of the arrows at almost all internal sites of the loop, as established by Theorem 2 and Corollary of \cite{our16}. This time delay leads to the subdiffusion law of RRW. 

\subsection{The spiral structure and number of RRW visits to the origin}\label{returnes}

In the RRW model the event signalling about the appearance of the ordered medium 
is the transition from the random walk on the initially random configuration of arrows to
subdiffusion. At the same time the subdiffusive behavior of the RRW model is inherently
connected with the regular character of returns of the RRW walker as is was shown in \cite{our16}.
To understand this RRW feature, it is also necessary to consider the spiral structure of the RRW.

To do this, we defined specific labels called nodes, following \cite{our16}.
Let $\mathcal{C}_i$ and $\mathcal{C}_{i+1}$ be two successive contours in the sequence $\mathcal{C}_1$, $\mathcal{C}_2$ ... There are
three possibilities for the disposition of $\mathcal{C}_{i+1}$ with respect to $\mathcal{C}_{i}$: (a) the set of sites $\{v\}_{\mathcal{C}_{i +1}}$ where arrows of $\mathcal{C}_{i+1}$ are attached has no sites in common with $\{v\}_{\mathcal{C}_i}$ and contour $\mathcal{C}_{i+1}$ is outside $\mathcal{C}_i$; (b) the set $\{v\}_{\mathcal{C}_{i +1}}$ has no common sites with $\{v\}_{\mathcal{C}_{i}}$ and contour $\mathcal{C}_{i}$ is inside $\mathcal{C}_{i+1}$; (c) the set $\{v\}_{\mathcal{C}_{i+1}}$ has at least one common site with $\{v\}_{\mathcal{C}_i}$ .{ To provide for condition (b), the contour $\{v\}_{\mathcal{C}_{i+1}}$  should contain sites visited at moments $t \leq t_i$ inside at the moment $t_{i+1}$. Otherwise, there are lattice sites outside $\{v\}_{\mathcal{C}_{i+1}}$  which do not connect with  at the moment $t_i$ by any path of arrows which is impossible for a single walk. When the cluster of visited sites grows, the probability of a contour enveloping the cluster of previously visited sites dramatically decreases and we can exclude case (b) from consideration.} Then, for a subset of labels $v_{i_1}$, $v_{i_2}$, ..., whose contours obey criterion (c) from the set of labels $v_{1}$, $v_{2}$, ...,  assume that $v_{i_1}$ coincides with $v_{1}$. The selected labels called "nodes". 

\begin{figure}[htbp]
\centerline{\includegraphics[width=90mm]{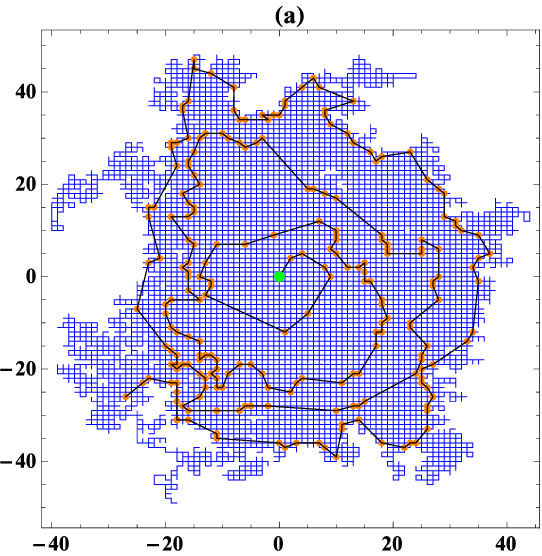}}
\caption{The example of rotor-router walk after realization of $\sim 10^4$ steps of walker. The green point is the center of the lattice. The edges and vertices of the lattice visited by the walker are blue-colored (walker's trajectory). The yellow-colored vertices are the nodes. The black line connecting the nodes illustrates the spiral structure of nodes described in the main text.}
\label{fig_3}
\end{figure}

\begin{figure}[htbp]
\centerline{\includegraphics[width=110mm]{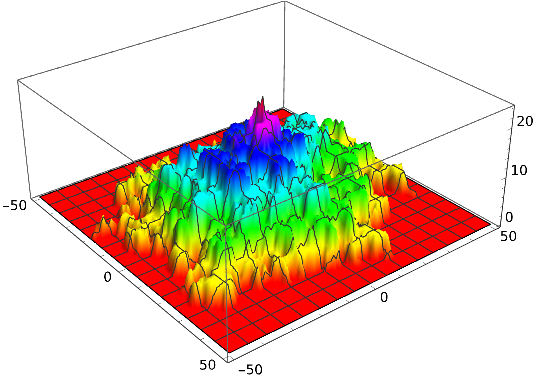}}
\caption{The number of visits of each vertex of the lattice is presented in Fig.\ \ref{fig_4} for the same realization of the rotor-router walk as in Fig.\ \ref{fig_3}.}
\label{fig_4}
\end{figure}

To better understand these rigorous definitions, it is worth noting that we have named the vertex by a label where the walker enters any closed clockwise contour formed by arrows. However, not all such labels become nodes. A node is considered to be a label that corresponds to the closure of a contour if it is not part of a previously closed loop. In other words, it does not lie completely inside an already existing structure. The concept of nodes enables us to connect the local characteristics of a rotor-router walk with the overall geometric structure. The sequence of nodes forms a spiral structure and the walker's trajectory are shown in Fig.\ \ref{fig_3}. If the spiral is random, it can be assumed to asymptotically approach the Archimedean spiral on average over all initial rotor configurations. Despite the simple spiral structure of the nodes, the walker's actual trajectory is quite complex. The number of visits of each vertex of the lattice is presented in Fig.\ \ref{fig_4} for the same realization of the rotor-router walk as in Fig.\ \ref{fig_3}.

The number of visits to the origin of $N_0$ during the walk depends on the number of turns of the spiral $n$ as \cite{our16}

\begin{equation}
N_0= 4 n + O(1)
\label{number}
\end{equation}
where the $O(1)$ term is due to possible visits to the origin before the moment when the first loop
of the spiral is formed. After the formation of the spiral structure of nodes, $n_0$, the
number of visits to the origin at each turn of the spiral is exactly becomes equal to $4$. The most surprising thing is that this result is true for any RRW even without averaging over the initial configurations.

Now we have three concepts: weakly reversible contours, labels marking clockwise contours, and a spiral-like structure of nodes. These concepts, according to the conclusions of \cite{our15} and \cite{our16},  explain the subdiffusive behavior of the RRW model and regular returns to the origin.

\section{Connection between DSB and RRW models}

{Fig.\ \ref{chrom_walker} schematically shows the movement of one end (open) of the DSB relative to the other (fixed), interacting with the medium around. We propose the simplified model, where the open end of DSB is identified as a walker of the RRW model, which, when moved, changes the properties of the environment, represented as a configuration of arrows.
At the same time, this evolving configuration of arrows (environment) governs the walk of the open end of the DSB (walker) and thus provides the mutual adaptation of the chromatin and its environment.

\begin{figure}[htbp]
\centerline{\includegraphics[height=130pt]{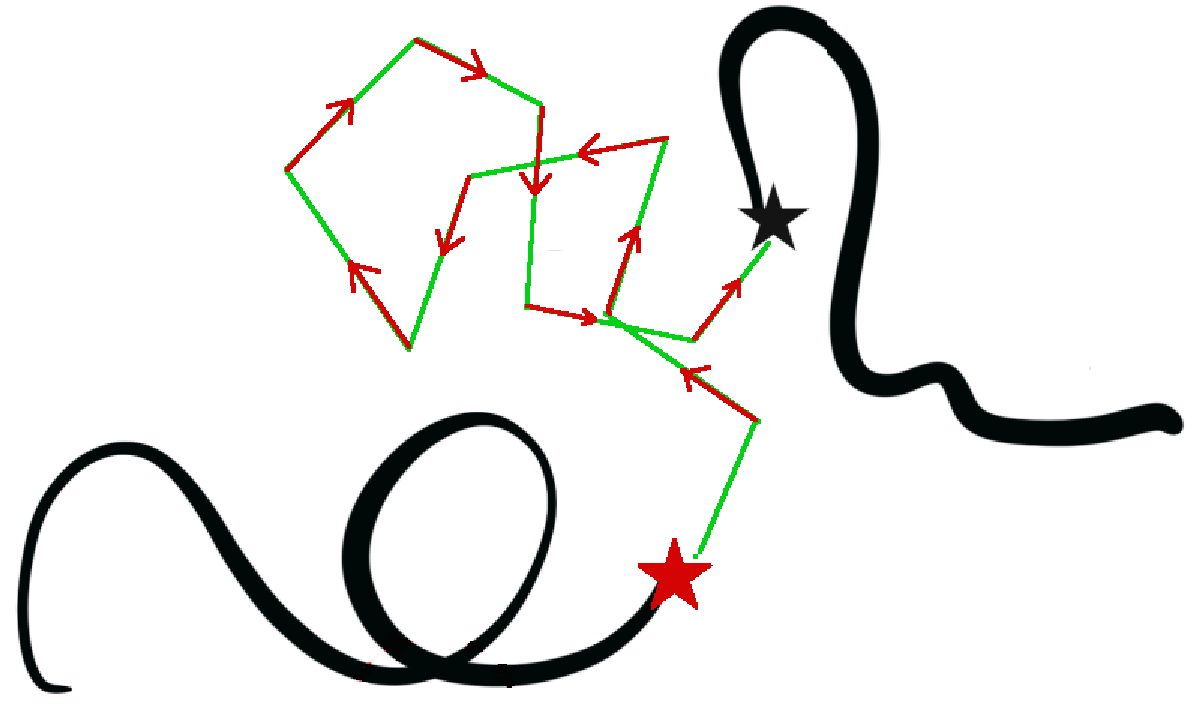}}
\caption{The schematic representation of the walk of the open end (black star) of the DSB, starts from the fixed end of the DSB (red star). The environment impacts the motion of the open end of DSB is depicted by red arrows.}
\label{chrom_walker}
\end{figure}
Despite the cell is a three-dimensional object, the chromatin motion can be two- and three-dimensional. For example, activation of GAL genes leads to a confinement in dynamic motility. The GAL locus is subject to subdiffusive movement, which after activation can become constrained to a two-dimensional sliding motion along the nuclear
envelope \cite{cabal}. That is why the issue of the dimensionality $d$ becomes crucial. 
The scaling law $\alpha=\frac{d}{d+1}$ provides a direct link between the physical dimensionality of the system and the diffusion exponent, a connection missing in fBM or Rouse models. In 2D ($d=2$) $\alpha=2/3$. This regime is highly relevant for chromatin associated with the nuclear lamina or confined in flattened territories. In 3D ($d=3$) $\alpha=3/4$. This describes motion in the bulk nucleoplasm. The experimentally observed exponents for chromatin often hover around $0.4-0.7$ \cite{shukron_2019_cell}. The RRW model naturally predicts values in this range without parameter tuning, suggesting that the "effective dimension" of the chromatin walk (influenced by fractal folding and obstacles) dictates its anomalous nature.

For now, we will examine this model on a two-dimensional square lattice, where the open end of the DNA double-strand break (DSB) moves away from the center of the lattice according to the RRW dynamics described in detail in section \ref{dynamics}.

The most significant aspect of DSB is the reorganization of the surrounding environment caused by the open end. DSB leads to the self-organization of proteins and other molecules around the break, according to a standard scenario involving a typical set of proteins involved in repair. The DNA damage triggered cH2AX formation, MDC1 recruitment, activation of RNF8 and RNF168 with the subsequent 53BP1 accumulation and phase separation, acting as scaffold for client molecules such as p53, which transiently interact with the 53BP1 compartments. We describe this phenomena in terms of regular reorganization of the environment in the RRW model. However, the DNA damage triggered biochemical events is not the sole mechanism providing DSB subdiffusion, which can be described in terms of our model. It is also consistent with the fact that individual chromosomes occupy distinct territories during interphase without mixing. The mentioned above chromosome territories \cite{meaburn2007}, slow down the normal diffusion of chromatin and should be interpreted as the insides of a clockwise cycle in the RRW. Thus, it is the clockwise cycles and their weak reversibility that lead to temporal delays within chromosomal territories. (see \ref{reversibility}). The chromatin organization and dynamics inside the nucleus is substantially affected by the nuclear matrix, providing a combination of stable and transient interactions between chromatin and the nuclear matrix \cite{davie1996} The clockwise cycle of arrows in the RRW describes the continuous interactions between chromatin and various non-chromatin structural elements, such as nuclear lamina, nucleoplasmic structures, and other proteins.
For instance, the binding of transcription factors to chromatin can alter its structure, which may affect the positioning and behavior of non-chromatin elements, thus creating a cyclical relationship essential for cellular homeostasis and response to environmental changes.

The effective reparation of the DSBs requires the close proximity of the broken ends of chromatin. The RRW model provides this feature through the mechanism of regular returns to the origin described above (\ref{returnes}).
In the context of DSBs reparation problem the return of the walker to the origin is necessary condition of reparation. At the same time, reparation process requires substantial reorganization of the environment, induced by DSBs. The close proximity of the broken ends of chromatin is a necessary but not the only condition.
Besides of the close proximity we also need the appropriate state of the environment and the ends we need to repair. We propose to describe this state in terms of RRW model as a initial orientation of arrow in the origin of the walk, because the initial state of arrow corresponds to the unbroken state of the chromatin molecule. In order to get this original orientation is necessary to make four turns of the arrow. One turn of the spiral described in Fig.\ \ref{fig_3} results to  the four visits to the origin according to the Equation (\ref{number}). On the square lattice the four visits to the origin results to the four turns of the arrow.
Thus, in terms of RRW model we can identify the repaired ends of chromatin as a state with initial configuration of arrow at the origin of walk obtained as a result of return to the origin.


\section{Conclusion}

The RRW model explains the the subdiffusive behavior of chromatin observed experimentally, for example in \cite{cabal}, \cite{girst2013}, and \cite{backlund}, which is caused by various factors such as the consequence of the organization of the environment around it as a result of the DNA damage response and the localization of chromatin in various nuclear compartments. The proposed model provides a simple way to describe the impact of this environment reorganization on the dynamics of double-strand breaks (DSBs) and the subdiffusion of DSB open end. In addition, the regular returns to the origin of RRW provides the efficient repair of DSB.

The novelty of our approach lies in the concept of Mutual Adaptation during DSB reparation. The pre-existing arrangement of heterochromatin blocks, LADs (Lamina Associated Domains), and TADs dictates the initial trajectory of the DSB. The break moves along the path of least resistance (following the rotors). The movement is not passive. The DSB is a signaling hub. As it translocates, it phosphorylates H2AX, recruits remodelers, and pushes against the matrix. This active work changes the environment. It rotates and redirects the rotors. The subdiffusive slowing down  is the energetic cost of this remodeling. The DSB moves slowly because it has to "build the road" as it walks. If the medium were static (passive), the DSB might be stuck forever (trapped) or diffuse normally. The remodeling allows it to move, but the process of remodeling imposes the subdiffusive constraint. 

The main advantage and at the same time the main restriction of our approach is that it give understanding of the general mechanism but not the detailed description of the reorganization of chromatin in the specific systems.

In this paper, we have focused on the two-dimensional case. According to the Equation (\ref{sub}) the subdiffusive behavior of the RRW model still remain in force for any dimension $d$. It is inspired us to consider the three-dimensional motion in order to understand the impact of dimensionality on chromatin reorganization and the processes of reparation of DSBs in future.

{\bf Acknowledgments}

S.F. acknowledge the financial support from the grant \\ EPSRC EP/V008641/1.
Y.M. acknowledge the financial support from the SCS of Armenia, grants No. 21T-1F307, 22AA-1C02, 24IRF/2-1C001.

{\bf Research data}

The source code used for numerical calculations is deposited on

https://github.com/prujenya/papoyan\_code.

\end{document}